# Micromechanical Modeling of Thermally Induced Residual Stresses in Sintered Nd–Fe–B Magnets

*Oleksandr Hrushko* , Inna Kyrytsya, Serhii Sukhorukov, Wilfried Hortschitz, and Thomas Schrefl*

Oleksandr Hrushko, Wilfried Hortschitz, and Thomas Schrefl

Department for Integrated Sensor Systems, University for Continuing Education Krems, 2700, Wr. Neustadt, Austria

*Corresponding author: oleksandr.hrushko@donau-uni.ac.at

Oleksandr Hrushko, Inna Kyrytsya, Serhii Sukhorukov

Vinnytsia National Technical University, Department of Technology and Automation of Mechanical Engineering, 21021, Vinnytsia, Ukraine

Funding: This work was funded by the European Union under Horizon Europe, Grant Agreement No. 101129888 (GREENE).

## Abstract

This study investigates thermally induced residual stresses and strains in a computationally generated polycrystalline $Nd_2Fe_{14}B$ system containing an intergranular phase. The finite-element model comprises 27 grains and employs symmetry boundary conditions. A 36-configuration full factorial study varies the intergranular phase Young’s modulus (40, 100, and 160 GPa), coefficient of linear thermal expansion (0, $1 \times 10^{-5}$, and $2 \times 10^{-5}$ $K^{-1}$), thickness (2 and 4 nm), and central-grain misorientation (45° and 90°). The mechanical response is characterized using volume-weighted von Mises stress measures and principal elastic strains, and the associated change in magnetocrystalline anisotropy (MA) is estimated. In the main factorial series, the volume-weighted mean von Mises stress within the most highly stressed 5 vol.% reaches approximately 600 MPa, while the maximum absolute principal elastic strain approaches 0.4%. Nd-, $Nd_{70}Cu_{30}$, and Cu-based intergranular phases produce maximum absolute principal elastic strains of approximately 0.10–0.30%, with the estimated MA reduction ranging from 1% for Nd and $Nd_{70}Cu_{30}$ to approximately 5% for Cu. A separate upper-bound scenario involving a large inclusion assigned the properties of neodymium oxide reaches approximately 830 MPa, 0.6% strain, and a 13% estimated local MA reduction. The mechanically induced local changes in MA were incorporated into micromagnetic simulations.

# 1. Introduction

Residual stresses are self-equilibrated mechanical fields that remain in a material after the external thermal or mechanical action responsible for their formation has ceased.[1] In engineering materials, they arise from heterogeneous plastic deformation, temperature gradients, phase transformations, lattice-parameter mismatch, and incompatibility of the free strains of adjacent structural constituents. Their consequences are governed not only by the maximum value, but also by the sign, tensorial state, spatial extent, and location relative to boundaries and defects. Therefore, a low mean stress over a macroscopic volume may coexist with substantial local stresses and strains at the scale of individual grains and interphase regions.[1]

Sintered Nd-Fe-B permanent magnets are a representative example of such a multiphase polycrystalline material. Their main magnetic phase is tetragonal $Nd_2Fe_{14}B$, which forms a textured grain matrix separated by thin intergranular phases (IGP), also referred to as grain-boundary phases, and larger secondary regions at multigrain junctions.[2,3] Microscopic studies have identified amorphous and crystalline Nd-rich intergranular films, metallic Nd-rich pockets, $NdO_x$, $Nd_2O_3$, and other chemically heterogeneous regions enriched in Cu, Ga, and other elements.[2,3] Their composition, thickness, continuity, and morphology depend on the starting material, sintering, heat treatment, cooling, and grain-boundary diffusion treatment.[4,5] Consequently, sintered Nd-Fe-B magnets should be regarded not as a material with a single reproducible microstructure, but as a processing-dependent class of multiphase systems.

Mechanical incompatibility is an intrinsic feature of this system. $Nd_2Fe_{14}B$ exhibits anisotropic elasticity and anisotropic thermal expansion.[6] Therefore, neighboring grains with different crystallographic orientations may undergo incompatible free strains even when their chemical compositions are identical. Additional mismatch arises between the $Nd_2Fe_{14}B$ matrix and intergranular or junction phases that differ in stiffness, coefficients of thermal expansion, and potentially solidification- or phase-transformation-induced strains. A thin compliant film may partially decouple neighboring grains mechanically, whereas a stiff inclusion or pocket interacting simultaneously with several grains may impose a more complex strain constraint.[7] The thermal history determines not only the temperature interval over which elastic incompatibility accumulates, but also the state of the intergranular network, the possibility of high-temperature relaxation, and the actual temperature at which a mechanically load-bearing microstructure forms.

Direct spatially resolved measurements confirm the presence of local lattice strains in $Nd_2Fe_{14}B$, but reveal substantially different levels depending on the type of adjoining region. Murakami et al. used artificial moiré fringes to determine the relative elongation or contraction of the spacing between the c planes of $Nd_2Fe_{14}B$.[8] The largest value, approximately 1.2%, was recorded near the boundary between $Nd_2Fe_{14}B$ and a metallic Nd-rich phase within a large intergranular pocket, over a distance of approximately 20 nm. For $Nd_2Fe_{14}B$ contacts with $Nd_2O_3$ and $NdO_x$, the characteristic amplitude was approximately 0.4–0.5%, whereas the strain measured near a thin IGP between two $Nd_2Fe_{14}B$ grains was about 0.1–0.2%.[8] Thus, the reported levels in that study ranged from nearly zero for a thin intergranular layer to values on the order of 0.01 near a large Nd-rich interphase region. In a recently published study, Guan et al. identified a gradient in microstrain within $Nd_2Fe_{14}B$ grains that decreased from the boundary region toward the grain center over distances of up to approximately 200 nm; local lattice distortions of up to approximately 3% were reported in individual nanoscale interphase regions.[9] That study also shows a correlation between the microstrain distribution and the magnetization-reversal sequence, highlighting the practical relevance of local mechanically or structurally induced distortions.

However, a measured change in interplanar spacing should not automatically be equated with residual elastic strain arising exclusively from cooling. The experimentally observed strain may include contributions from thermal incompatibility as well as local compositional or lattice mismatch, solidification, phase transformations, and defect structure.[1,7] The result may also be affected by the selected reference region, the orientation of the measured directions, the thickness and geometry of the electron-transparent lamella, relaxation after the formation of free surfaces, and possible lamella bending.[10,11] Quantitative reproduction of such fields requires information on the three-dimensional geometry, phase composition and structure of the intergranular regions, orientations of neighboring grains, thermal history, and mechanical properties of each phase. Consequently, current measurements convincingly demonstrate substantial lattice-parameter gradients, while simultaneously reinforcing the need for a physically consistent model of their mechanical origin.

The scope of the present work is restricted to this mechanical problem. The possible influence of strain on magnetic properties is treated as practical motivation and an external criterion of significance. Previous phenomenological, first-principles, and micromagnetic studies have shown that strain can modify the magnetocrystalline anisotropy (MA) of $Nd_2Fe_{14}B$ (denoted $K_1$) and thereby affect the conditions for the nucleation of reverse magnetization.[12,13] At the same time, $K_1$ is a key input parameter for calculating the magnetic characteristics of a permanent-magnet material.[14–16] Recent calculations of magnetoelastic coefficients further indicate a tensorial and moderately linear relationship between strain and $K_1$. According to that study, the strain sensitivity of the MA of an $Nd_2Fe_{14}B$ crystal is expressed as[17]

$$K_{1,me} = 0.5\left(B_{11} + B_{12}\right)\left(\varepsilon_a + \varepsilon_b\right) - B_{13}\varepsilon_c, \tag{1}$$

where $\varepsilon_a, \varepsilon_b, \varepsilon_c$ are the crystal strains along its principal crystallographic axes, $B_{11} = 75\,MJ \cdot m^{-3}$, $B_{12} = -13\,MJ \cdot m^{-3}$, $B_{13} = -81.1\,MJ \cdot m^{-3}$ are the magnetoelastic coupling coefficients.

These results indicate that a functional assessment should account for both the scalar amplitudes of the strain components in the crystallographic coordinate system and their signs. Equation (1) may therefore serve as a composite criterion for the mechanical state of an $Nd_2Fe_{14}B$ crystal as projected onto its intrinsic magnetic properties.

Despite recent progress in the experimental identification of microstrains, the mechanical origin of the observed fields remains insufficiently defined. Existing studies do not provide a unified validated framework that simultaneously accounts for the anisotropy of $Nd_2Fe_{14}B$, the orientations of neighboring grains, mechanically distinct intergranular and junction phases, thermal history, controlled changes in geometry, and the distinction between a two-dimensional section and a three-dimensional volume. Without such a framework, it is difficult to determine which strain levels can be caused by thermal mismatch alone, when additional eigenstrains associated with solidification or transformations are required, and how representative local experimental values are of the bulk material.

The aim of the present work is to develop a microstructure-informed continuum model of residual stresses and strains in sintered Nd-Fe-B magnets. The study seeks to establish mechanically admissible ranges of residual fields, identify the governing thermomechanical, geometrical, and thermal factors, and assess the capabilities and limitations of analytical and simulation-based representations.

The calculations show that thermal-expansion mismatch can generate significant local stresses and strains, whereas the highest experimentally reported distortions likely require additional transformation, compositional, or defect-related eigenstrains.

## 2. Materials and Methods

The main phase in all models is tetragonal $Nd_2Fe_{14}B$. Its mechanical behavior is defined by the full anisotropic elasticity tensor, while thermal strain is described by the thermal-expansion tensor in the crystallographic coordinate system (**Appendix A**). For each grain, both tensors are transformed into the global coordinate system according to the prescribed orientation. This treatment is required because grains with different orientations may have the same chemical composition but different free thermal strains and effective stiffnesses along a common boundary.[6,18]

The working values used for $Nd_2Fe_{14}B$ are $C_{11}$ = 234 GPa, $C_{12}$ = 92 GPa, $C_{13}$ = 88 GPa, $C_{33}$ = 228 GPa, $C_{44}$ = 64 GPa, and $C_{66}$ = 54 GPa. Tetragonal symmetry gives $C_{22} = C_{11}$, $C_{23} = C_{13}$, and $C_{55} = C_{44}$ in Voigt notation.[6] The thermal-expansion coefficients were taken as $\alpha_{\mathrm{a}} = \alpha_{\mathrm{b}} = -0.75 \times 10^{-6}$ $K^{-1}$ and $\alpha_{\mathrm{c}} = 6.2 \times 10^{-6}$ $K^{-1}$, corresponding to the temperature interval from 800 to 300 K.[18]

The reference temperature $T_{\mathrm{ref}} \approx 527$ °C = 800 K defines the state below which the microstructure retains the elastic strain incompatibility that develops between the phases during cooling. It approximately corresponds to the solidification temperature of a low-melting Nd-based IGP containing Cu, Fe, Ga, and other constituents. In particular, the prospective Nd–Cu alloy with a mass ratio of 70:30 is close to the eutectic composition and has a melting temperature of approximately 800 K, while the volume fraction of the IGP may reach 20% or more.[19,20] The adopted $T_{\mathrm{ref}}$ corresponds to a cooling interval to room temperature of $\Delta T$ = 500 K and is treated as a conservative working scenario for the initial stress-free temperature.

However, the thermomechanical properties of the IGP and secondary phases in real multiphase systems remain unknown in most cases and, except for certain pure metals and model compositions, have not been determined experimentally. This creates substantial uncertainty in defining the input parameters of the model. Additional sources of uncertainty include heterogeneity in the phase and structural state of the intergranular phase, chemical-composition gradients, and local variations in its thickness.[3,21]

Based on data for pure constituents and approximate rule-of-mixtures estimates, a broad range of effective thermomechanical properties can be expected for the intergranular material.[22] In the parametric analysis, the Young’s modulus of the IGP was varied from 40 to 160 GPa, and its coefficient of linear thermal expansion from 0 to $2 \times 10^{-5}$ $K^{-1}$ (**Table 1**). These limits are treated as the investigated model-parameter range rather than as experimentally established bounds for the properties of a specific IGP.

The baseline calculations were performed under the assumptions of small strains and linear thermoelasticity.[23] The total strain is represented as the sum of the elastic and free strains, and the stress is defined by

$$\sigma = C : (\varepsilon - \varepsilon^0), \tag{2}$$

where $\sigma$ is the stress tensor, $C$ is the elasticity tensor, $\varepsilon$ is the total-strain tensor, and $\varepsilon^0$ is the free-strain tensor. In the thermal scenario considered here, $\varepsilon^0$ is determined by the thermal expansion of the phases. The interfaces are assumed to be perfectly bonded; interfacial sliding and separation are not considered.

**Table 1.** Young’s moduli and coefficients of linear thermal expansion of selected materials

| Material | $E$ [GPa] | $\alpha$ [$K^{-1}$] | Source, remark |
| --- | --- | --- | --- |
| Nd | 41 | $9.6 \times 10^{-6}$ | [42], elastically isotropic |
| Cu | 128 | $16.6 \times 10^{-6}$ | [42], elastically isotropic |
| $Nd_{70}Cu_{30}$ | ≈ 80 | $\approx 1 \times 10^{-5}$ | Estimated using a rule-of-mixtures[45] |
| NdO | 139–285 | Unknown | [32], elastically anisotropic cubic phase |
| $Nd_2O_3$ | 110–140 | 9.2–16.2 $\times 10^{-6}$ | [33], [43], [44], elastically anisotropic cubic phase |
| Effective IGP | 40–160 | 0–2 $\times 10^{-5}$ | Hypothetical parameter range, isotropic |

Analytical and numerical methods are used in this study to evaluate residual stresses. Analytical solutions are applied to problems for which strain compatibility, mechanical equilibrium, and symmetry conditions can be formulated explicitly, namely two $Nd_2Fe_{14}B$ grains with a planar boundary and two grains separated by a thin IGP. These solutions establish the dependence on the mismatch between the thermal-expansion coefficients of the phases, their relative stiffnesses, characteristic dimensions, and the temperature interval. The principal results were obtained using the finite-element method applied to anisotropic multiphase three-dimensional models for which no analytical solution is available or for which such a solution would require substantial simplifications. Experimental data from published studies are used for indirect comparison with the calculated strain values and length scales.[8,9]

The three-dimensional finite-element simulations are based on a synthetic polycrystalline model with a prescribed grain-size distribution and an IGP. Similar models are frequently used in micromagnetic simulations of $Nd_2Fe_{14}B$-based materials.[24,25]

The commercial LS-DYNA software package was used to simulate the mechanical response of the system, together with additional tools for model generation and post-processing.[26]

The geometrical models for the principal case, namely 27-grain polycrystals, were generated using Neper 5.0.0.[27] A grain-growth morphology was used (-morpho gg), characterized by a lognormal distribution of equivalent grain diameters and increased grain sphericity, thereby providing more realistic heterogeneity in grain size and shape than a standard Voronoi tessellation.[28] The models were then processed in SALOME 9.14.0 to construct the IGP and generate the finite-element mesh, which was exported in .unv format.[29] The resulting meshes were converted into LS-DYNA .k input files. The simulation results were converted into .vtu format, visualized in ParaView 6.0.1,[30] statistically processed, and exported to the MaMMoS micromagnetic solver.[31] The geometry and finite-element mesh were generated with account taken of the discretization-quality requirements of both the mechanical and micromagnetic solvers.

## 3. Theoretical Background: Two Crystals with a Planar Interface

Consider the interaction of two anisotropic bodies, hereafter denoted as bodies 1 and 2, having the shape of parallelepipeds and sharing a common face lying in the $ZX$ plane (**Figure 1a**). The dimensions of the bodies along the $Y$ axis are assumed to be substantially smaller than their characteristic dimensions along the $X$ and $Z$ axes. The stress–strain state is heterogeneous near the external boundaries of the bodies; however, a quasi-stationary region develops with increasing distance from these boundaries. The mechanical model shown in **Figure 1c** is used to analyze the stress–strain state in this region.

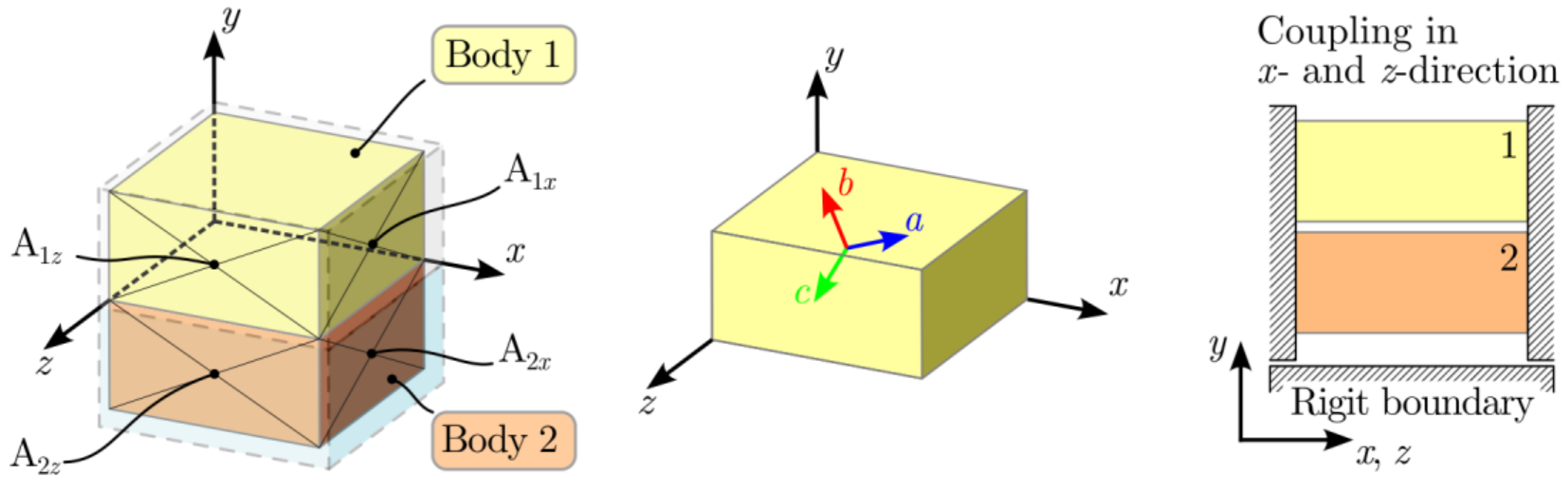

a) b) c)

**Figure 1.** Schematic representation of a) the interaction between two anisotropic bodies, b) the local (material-) coordinate system and c) possible simplifications of the mechanical model.

A temperature change produces free thermal strains in each anisotropic body. Owing to the mechanical interaction between the bodies, the incompatibility of these strains generates stresses and the corresponding elastic strains. The derivation of the relevant relationships is provided in **Appendix B**. The thermally induced elastic strains in the quasi-stationary region, defined by Equations (B12) and (B13), are expressed per unit temperature change in terms of relative parameters and composite coefficients as follows:

$$\overline{\varepsilon_{1x}^{el}} = \frac{\varepsilon_{1x}^{el}}{\Delta T} = \Delta_{\alpha x} K_{\nu x} \left( 1 + \frac{1}{K_{Ax} K_{Ex}} \right)^{-1}; \tag{3}$$

$$\overline{\varepsilon_{1z}^{el}} = \frac{\varepsilon_{1z}^{el}}{\Delta T} = \Delta_{\alpha z} K_{\nu z} \left( 1 + \frac{1}{K_{Az} K_{Ez}} \right)^{-1}, \tag{4}$$

where

$\varepsilon_{1x}^{el} = \varepsilon_{1x}^{\sigma_x} - \nu_{1xz} \varepsilon_{1z}^{\sigma_z}$, $\varepsilon_{1z}^{el} = \varepsilon_{1z}^{\sigma_z} - \nu_{1zx} \varepsilon_{1x}^{\sigma_x}$ are the elastic strains of body 1, excluding the free thermal elongations $\varepsilon_{1x}^{T}$, $\varepsilon_{1z}^{T}$;

$K_{Ax} = A_{2x} / A_{1x}$, $K_{Az} = A_{2z} / A_{1z}$ are the ratios of the cross-sectional areas of the bodies in the corresponding directions;

$\Delta_{\alpha x} = \alpha_{2x} - \alpha_{1x}$, $\Delta_{\alpha z} = \alpha_{2z} - \alpha_{1z}$ are the differences between the coefficients of linear thermal expansion;

$K_{Ex} = E_{2x} / E_{1x}$, $K_{Ez} = E_{2z} / E_{1z}$ are the ratios of the Young’s moduli in the corresponding directions;

$$K_{\nu x} = \frac{\nu_{1xz} \left( \dfrac{\alpha_{1z} - \alpha_{2z}}{\alpha_{1x} - \alpha_{2x}} \right) + 1}{\nu_{1xz} \nu_{2zx} - 1}; \tag{5}$$

$$K_{\nu z} = \frac{\nu_{1zx} \left( \dfrac{\alpha_{1x} - \alpha_{2x}}{\alpha_{1z} - \alpha_{2z}} \right) + 1}{\nu_{1zx} \nu_{2xz} - 1}, \tag{6}$$

where the quantities defined in Equations (5)–(6) are composite factors that include Poisson’s ratio.

The mechanical properties of an anisotropic material depend on the orientation of its principal axes, which must be considered when applying the derived relationships. The stiffness and compliance matrices of a single $Nd_2Fe_{14}B$ crystal, together with the directional and temperature dependences of the Young’s modulus and coefficient of linear thermal expansion, are provided in Appendix B.

**Table 2** summarizes calculations performed using the model considered here. They characterize the sensitivity of the simplest two-component system to thermally induced strains for a temperature change of 500 K, together with the corresponding stress and strain levels. For two identical, maximally misoriented $Nd_2Fe_{14}B$ crystals, the calculated elastic strains are approximately 0.1–0.2%, while the maximum stresses reach 330 MPa. A similar strain amplitude was measured by Murakami et al.[8] When a Cu-based IGP is present at an IGP volume fraction of 10%, the maximum stresses in the $Nd_2Fe_{14}B$ crystal decrease to approximately 70 MPa.

**Table 2.** Selected calculations based on the model described by (3) and (4)

| Orientation of crystal 1 ($Nd_2Fe_{14}B$) | Material of crystal 2 | Orientation of crystal 2 (Figure 1a) | $K_A$ [-] | $\sigma_{x1}$ [MPa] | $\varepsilon_{x1}$ [%] | $\sigma_{z1}$ [MPa] | $\varepsilon_{z1}$ [%] |
| --- | --- | --- | --- | --- | --- | --- | --- |
| *c* – horizontal, *b* – vertical | $Nd_2Fe_{14}B$ | *a* – horizontal, *b* – vertical | 1 | 238 | 0.17 | -241 | -0.18 |
| *c* – horizontal, *b* – vertical | $Nd_2Fe_{14}B$ | *a* – horizontal, *c* – vertical | 1 | 330 | 0.17 | 87 | 0.001 |
| *c* – horizontal, *b* – vertical | Cu | *a* – horizontal, *c* – vertical | 0.1 | -52 | -0.018 | -69 | -0.032 |

Reducing the model to the interaction of two bonded crystal bodies only along the *X* axis, that is, to a one-dimensional form of the boundary conditions (Figure 1b), introduces additional assumptions but enables the solution to be presented graphically. **Figure 2** shows the thermally induced elastic strain per temperature change of 1 K as a function of the ratio between the Young’s moduli of bodies 1 and 2 for equal cross-sectional areas. The family of curves corresponds to different values of the difference between the coefficients of linear thermal expansion of bodies 1 and 2. In particular, $\Delta\alpha = \alpha_{max} - \alpha_{min} = 6.95 \times 10^{-6}\ K^{-1} \cong 7 \times 10^{-6}\ K^{-1}$ corresponds to the maximum possible difference between the coefficients of two neighboring $Nd_2Fe_{14}B$ crystals; $\Delta\alpha = -16.95 \times 10^{-6}\ K^{-1}$ corresponds to the maximum difference between coefficients of $Nd_2Fe_{14}B$ and $Nd_2O_3$ crystals and so on.

When the relative orientation of the principal axes of the two anisotropic bodies is unknown in advance, regions bounded by limiting combinations of Young’s moduli and coefficients of linear thermal expansion can be identified in the graph. This representation enables a comparative assessment of the thermally induced strain level when the input parameters are uncertain.

In Figure 2, textured shading indicates the regions bounded by limiting combinations of the mechanical and thermophysical properties of the corresponding materials. In particular, a region is shown for neodymium oxide phases, which may have heterogeneous chemical and phase compositions in sintered Nd–Fe–B magnets and are collectively denoted as $NdO_x$.[20] Analysis of the limiting parameter combinations indicates that direct contact between a neodymium oxide phase and the main $Nd_2Fe_{14}B$ phase may potentially produce stresses and strains up to three times greater than the corresponding values for direct contact between two unfavorably oriented $Nd_2Fe_{14}B$ crystals.

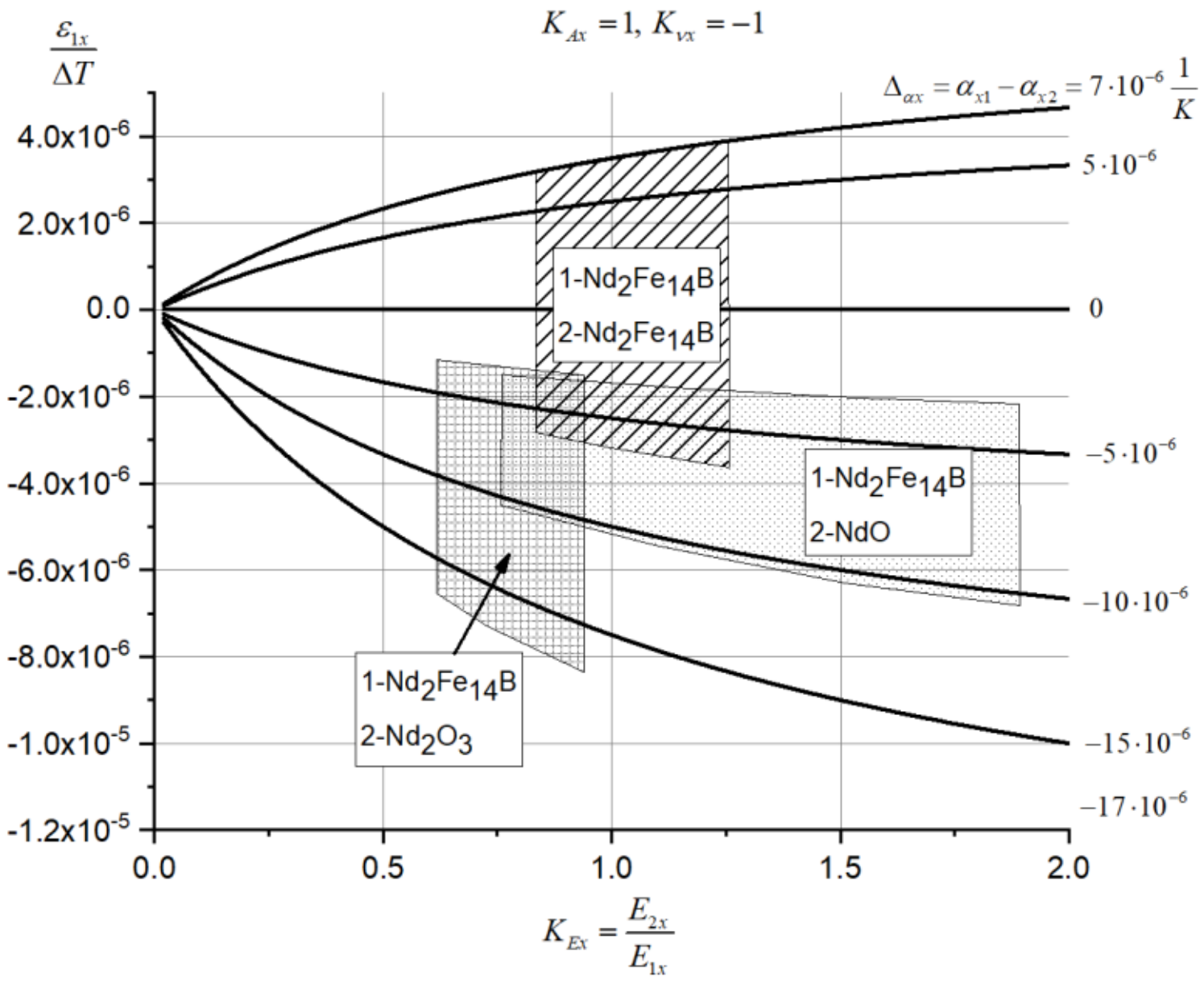

**Figure 2.** Graphical interpretation of the analytical model: influence of the thermomechanical properties of the materials on thermally induced strains.

Although the model provides an analytical estimate of thermally induced residual stresses and strains in the simplest system, it remains far removed from real conditions because it does not account for grain morphology, the polycrystalline nature of the system, specific boundary conditions, and other factors. Nevertheless, the theoretical model also provides a basis for further analysis and generalization of the finite-element simulation results. In particular, it enables the quantities of interest to be expressed through composite parameters representing linear combinations of the corresponding dimensionless ratios.

## 4. Finite-Element Modeling

The cubic computational domain of the 27-grain polycrystal had an edge length of 150 nm. Symmetry boundary conditions were applied on three mutually perpendicular faces of the cubic domain. This representation corresponds to a system of $8 \times 27 = 216$ grains generated by mirroring the original 27-grain structure across three mutually perpendicular symmetry planes of the cube.

The IGP thickness was set to 2 and 4 nm, corresponding to the lower part of the experimentally observed range of intergranular-layer thicknesses in sintered Nd–Fe–B magnets.[34] For the mechanical analysis, these parameters were also characterized by the relative volume fraction of the IGP, which was 0.12 for a thickness of 2 nm and 0.25 for a thickness of 4 nm. The absolute dimensions of the computational domain are essential for micromagnetic modeling, whereas the results of the linear-elastic mechanical analysis are applicable to geometrically similar models irrespective of their absolute scale.

The computational domain was discretized using four-node tetrahedral finite elements. Mesh convergence was assessed for minimum element edge lengths of 1.5, 2, and 3 nm. In the central regions of the grains, where the stress gradients were small, the element size was increased by a factor of four to reduce the computational cost. Because the results obtained with minimum edge lengths of 1.5 and 2 nm showed no substantial visual differences, a minimum edge length of 2 nm was used in the subsequent calculations. The meshes contained approximately 3.0 and 3.8 million finite elements for the models with IGP thicknesses of 2 and 4 nm, respectively.

For each grain, the direction of the easy magnetization axis of the $Nd_2Fe_{14}B$ phase was assigned to coincide with its crystallographic c axis. The axes of most grains had random angular deviations of up to 5° from the global z direction, whereas misorientation angles of 45° and 90° were considered for the central grain (**Figure 3**). This distribution approximately reproduces the texture of anisotropic Nd–Fe–B magnets formed by aligning powder particles in an external magnetic field and subsequently fixing their orientations by compaction. Owing to geometrical and microstructural heterogeneity, perfect alignment of the c axes is practically unattainable.[35]

In the LS-DYNA .k files, anisotropic material properties and thermal loading were defined using *MAT_ANISOTROPIC_ELASTIC_TITLE and *LOAD_THERMAL_LOAD_CURVE, respectively.

Thermally induced stresses were simulated within a full-factorial computational study at a fixed temperature change. The Young’s modulus and coefficient of linear thermal expansion of the IGP were varied at three levels, while its thickness and the rotation angle of the central grain relative to the preferred crystallographic orientation of the system each took two values. Failure criteria and plasticity models were not applied because reliable data on the corresponding properties of the IGP and secondary phases are unavailable. Furthermore, the $Nd_2Fe_{14}B$ single crystals constituting the grains exhibit practically no plastic deformation at temperatures below 900 °C;[36] therefore, plasticity of the main phase was likewise not included in the model.

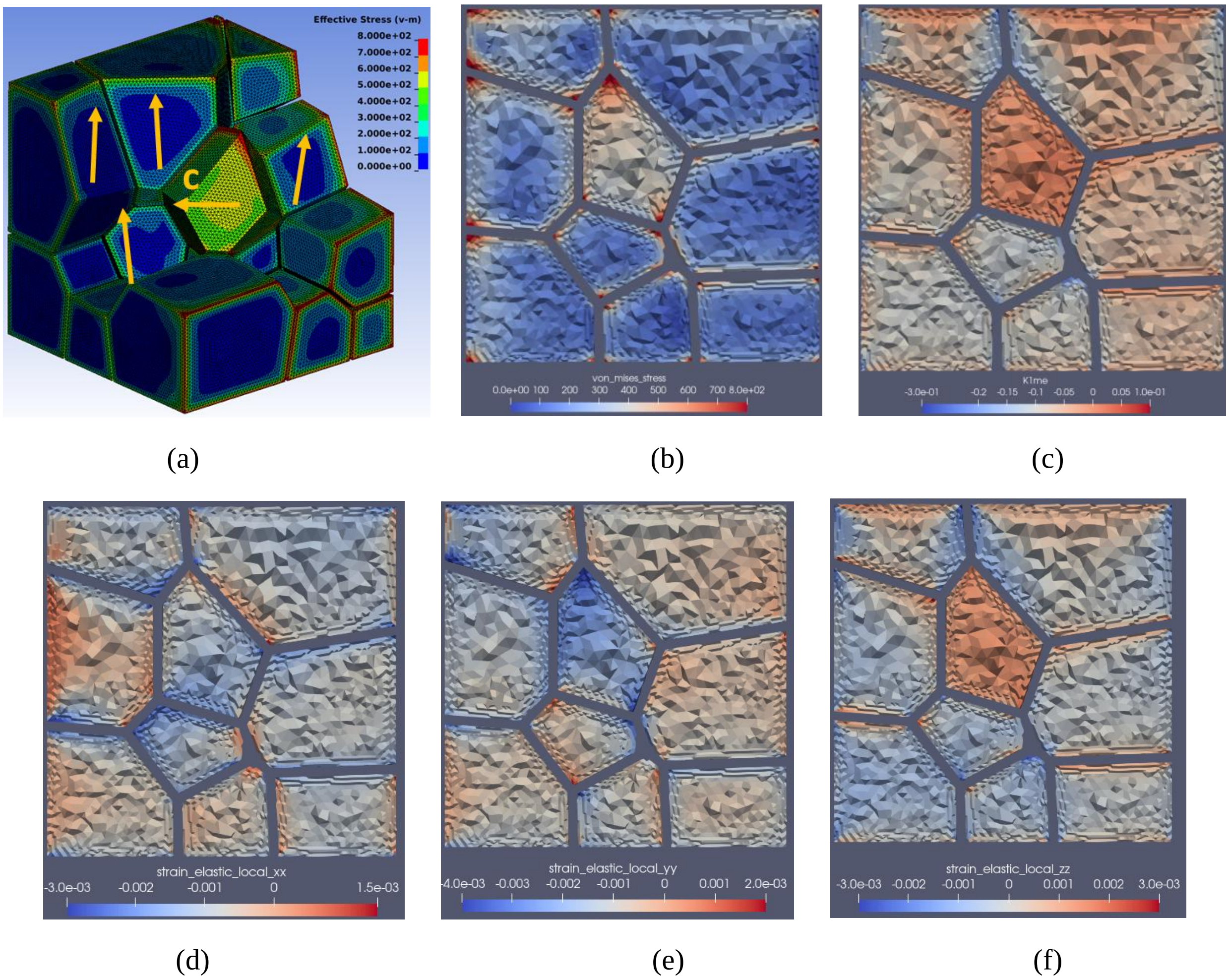

**Figure 3.** Distribution of the von Mises stress in the 27-grain computational model for a central-grain misorientation angle of 90°, an IGP coefficient of linear thermal expansion $\alpha = 2 \times 10^{-5}$ $K^{-1}$, a Young’s modulus $E$ = 160 GPa, and a thickness of 4 nm: (a) volumetric model with a schematic representation of the crystallographic c-axis orientations; (b) representative section showing the von Mises stress distribution; (c) the same section showing the strain-induced change in MA according to Equation (1); and (d)–(f) the same section showing the axial-strain distributions in the local crystallographic coordinate systems.

The von Mises stress was used as a composite characteristic of the stress state in the main $Nd_2Fe_{14}B$ phase. It is a non-negative scalar measure of the intensity of the deviatoric component of a multiaxial stress state and was used primarily to compare residual-stress intensities among different model configurations. The absolute maximum local stress was not regarded as a robust metric because it is often overestimated owing to inherent numerical noise. Therefore, quantitative characterization was based on the volume-weighted mean stress within the most highly stressed 5 vol.% of the main phase, $\sigma_{max5}$ (**Figure 4**). The volume-weighted mean over the entire analyzed volume, $\sigma_{mean}$, was also evaluated to characterize the integral mechanical response of the main phase.

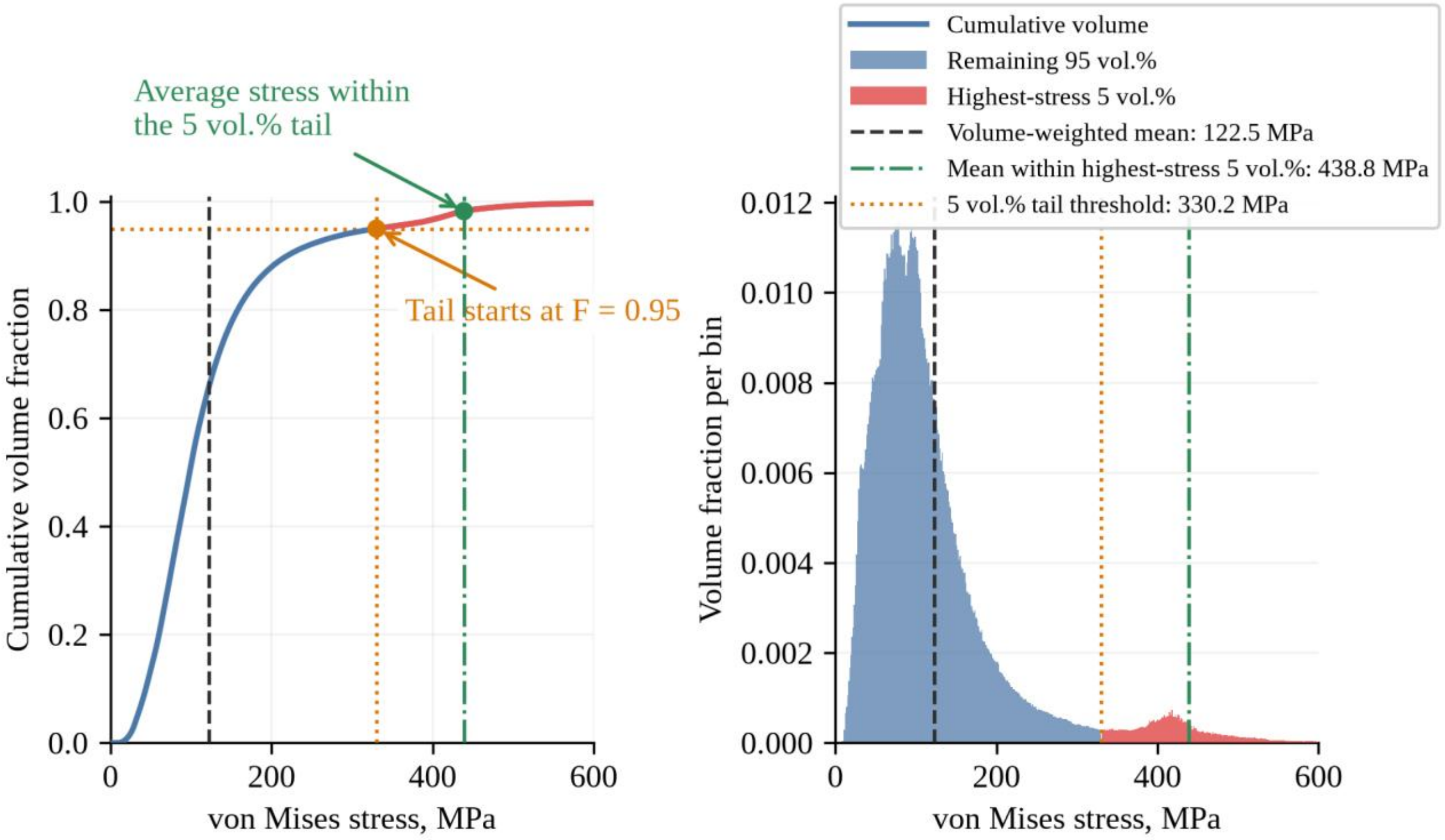

a) b)

**Figure 4.** Volume-weighted von Mises stress distribution for the model with an IGP thickness of 2 nm, $E_{\text{IGP}}$ = 160 GPa, $\alpha_{\text{IGP}} = 2 \times 10^{-5}$ $K^{-1}$ and a definition of $\sigma_{\text{max5}}$ metric: (a) cumulative physical-volume fraction; (b) corresponding volume-weighted histogram.

To analyze the simulation results, a composite parameter $\chi$, hereafter termed the generalized thermal stiffness of the intergranular phase, is introduced:

$$\chi = E_{IGP} \cdot \Delta\alpha \cdot V_{rel} \cdot T_{rel}, \tag{7}$$

where $E_{IGP}$ is the Young’s modulus of the IGP;

$$\Delta\alpha = \alpha_{IGP} - \bar{\alpha}_{NdFeB}$$

is the difference between the coefficient of linear thermal expansion of the IGP, $\alpha_{IGP}$, and the coefficient $\bar{\alpha}_{NdFeB}$;

$$\bar{\alpha}_{NdFeB} = \frac{2\alpha_a + \alpha_c}{3}$$

is the orientation-averaged coefficient of linear thermal expansion of the $Nd_2Fe_{14}B$ phase, where $\alpha_a$ and $\alpha_c$ are the coefficients along the corresponding crystallographic axes;

$$V_{rel} = \frac{V_{IGP}}{V_{NdFeB}}$$

is the ratio of the IGP volume $V_{IGP}$ to the main-phase volume $V_{NdFeB}$;

$$T_{rel} = \frac{\Delta T_{act}}{\Delta T_{FE}}$$

is the dimensionless temperature-scaling factor;

$$\Delta T_{FE} = 500 \ K$$

is the magnitude of the temperature change used in the finite-element simulations; and

$$\Delta T_{act} = T_1 - T_{room}$$

is the actual cooling interval between the temperature $T_1$, at which the IGP solidifies after sintering or subsequent annealing, and room temperature $T_{room}$.

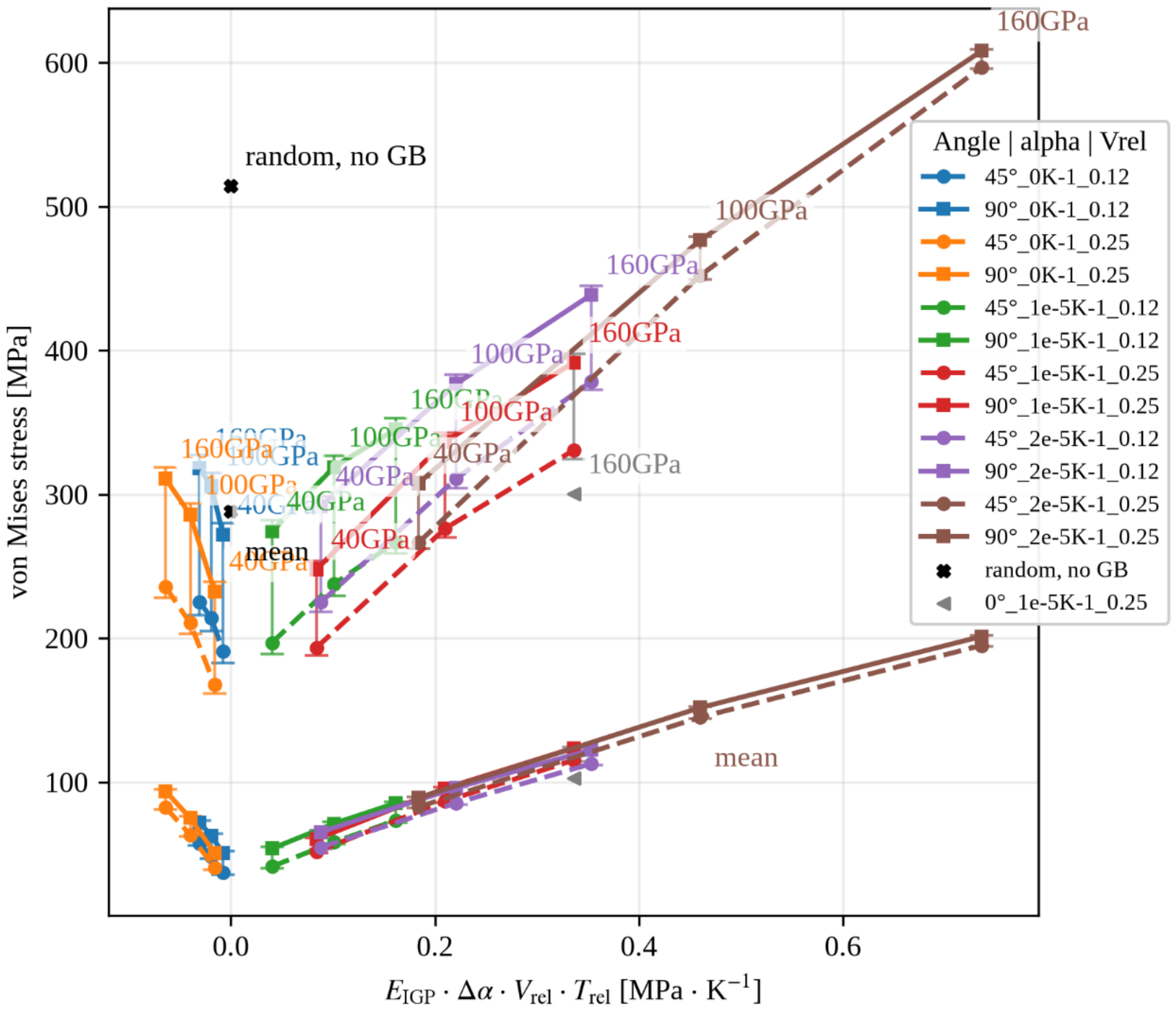

**Figure 5.** Families of the volume-weighted mean von Mises stress within the most highly stressed 5 vol.% of the main phase, $\sigma_{max5}$, and the volume-weighted mean von Mises stress over the full analyzed volume, $\sigma_{mean}$.

The parameter $\chi$ combines the effects of the stiffness and thermal expansion of the IGP, its relative volume, and the actual temperature interval. When $E_{IGP}$ is expressed in MPa and $\Delta\alpha$ in $K^{-1}$, $\chi$ has units of $MPa \cdot K^{-1}$.

**Figure 5** presents families of relationships between the von Mises stress metrics $\sigma_{max5}$ and $\sigma_{mean}$ and the varied model parameters.

The quantities studied increased monotonically with $\chi$, following visually quasi-linear trends. In particular, as $\chi$ increased from 0 to 0.75 $MPa·K^{-1}$, the volume-weighted mean von Mises stress $\sigma_{mean}$ increased from 37–51 to 195–201 MPa, whereas the mean within the most highly stressed 5 vol.%, $\sigma_{max5}$, increased from 167–232 to 597–608 MPa. The difference between the overall mean and $\sigma_{max5}$ indicates substantial spatial heterogeneity of the stress distribution, as is also evident from the example in Figure 3. For identical $E_{IGP}$, $\Delta\alpha$, and $V_{rel}$ values, the calculated von Mises equivalent stresses for central-grain orientations of45° and 90° deviated by 2–16% from the mean value of the corresponding pair of simulations. This indicates a moderate influence of the crystallographic-axis deviation of individual grains on the von Mises stress in a textured magnet containing an IGP. For visual clarity, the 45° and 90° cases are shown in the same color and connected by vertical lines. Figure 5 also shows separate points for cases without misorientation of the central grain relative to the other grains in the system, namely the 0° case with $E_{IGP}$ = 160 GPa and $V_{rel}$ = 0.25. In the absence of an IGP, the thermal stresses are zero for a fully textured system, whereas for a fully random distribution of the crystallographic axes they are, in most cases, substantially higher than when an IGP is present; this case is also indicated by a marker in Figure 5. A lower generalized thermal stiffness $\chi$ provides stronger mechanical isolation between individual grains, resulting in lower stresses in the main phase.

Within the investigated parameter range, the principal elastic strains in the grains of the main phase ranged from −0.4% to 0.3% (Figure 3). These limiting values correspond to the most highly loaded computational configuration and decrease proportionally toward zero as $\chi$ approaches zero. The resulting range may represent an upper-bound estimate because it combines limiting values of the varied parameters and relies on idealized modeling assumptions, including linear-elastic material behavior and perfectly bonded interfaces. Conversely, volume changes associated with possible phase transformations, as well as the effects of secondary-phase inclusions not explicitly represented in the model, could generate additional local stresses.

## 5. Discussion

A distinctive feature of the plot in Figure 5 is its generalized representation. In practical terms, if the production route of an Nd–Fe–B magnet changes, for example through a different annealing temperature or cooling interval, a different IGP content, or different elastic and thermophysical properties of this phase, $\chi$ can be recalculated and the corresponding estimated stress range can be obtained from the plot. This application is particularly useful at an early stage of analysis, when a separate full-scale finite-element simulation for every possible parameter combination is impractical. However, the estimate should preferably be obtained by interpolation within the domain covered by the original calculations. The accuracy of any surrogate relationship depends on the number and distribution of supporting points in the parameter space; therefore, extrapolation beyond the investigated range requires separate verification.[37] The transfer of these finite-element relationships to other polycrystalline materials should be regarded as a generalization hypothesis, applicable only to the approximately linear relationship between the von Mises stress and positive values of the IGP thermal-stiffness parameter $\chi$. Such a generalization is most justified for systems with similar grain and intergranular-region morphologies, in which the residual stresses are governed predominantly by the mismatch between the coefficients of thermal expansion of the phases and the mechanical response satisfies the assumptions of the original model.

The graphical relationship is particularly useful when the input data are uncertain because it enables the sensitivity of the results to parameter ranges to be assessed. The admissible range of $\chi$ defines the expected intervals of von Mises stress and the corresponding ranges of changes in the magnetic characteristics.

The strain-induced contribution $K_{1me}$ was calculated using Equation (1). To evaluate the most unfavorable regions, its volume-weighted mean within the lowest 5 vol.% of the main phase, $K_{1me5}$, was used because a local reduction in MA promotes the nucleation of reverse domains and reduces coercivity.[12,13] For this family of plots, the results are presented as a function of the reduced parameter $\chi^* = \chi/V_{rel} = E_{IGP} \cdot \Delta\alpha \cdot T_{rel}$, which excludes the relative IGP volume (**Figure 6**). The reduced parameter combines the thermal and mechanical properties and enables the effects of different intergranular materials to be compared.

For a 4 nm Cu intergranular layer, the effective magnetic anisotropy $K_1$ is reduced by approximately 0.15 $MJ \cdot m^{-3}$, whereas for an Nd-based IGP it lies in the range 0.030–0.035 $MJ \cdot m^{-3}$. For the $Nd_{70}Cu_{30}$ eutectic, accounting for uncertainty in its thermomechanical properties corresponding, for example, to a ±20% variation in the generalized thermal stiffness, the calculated reduction in $K_{1me5}$ is 0.036–0.050 $MJ \cdot m^{-3}$. These results show that Cu and materials with similar thermomechanical properties have a more pronounced adverse effect on $K_{1me5}$ than pure Nd or the $Nd_{70}Cu_{30}$ eutectic alloy.

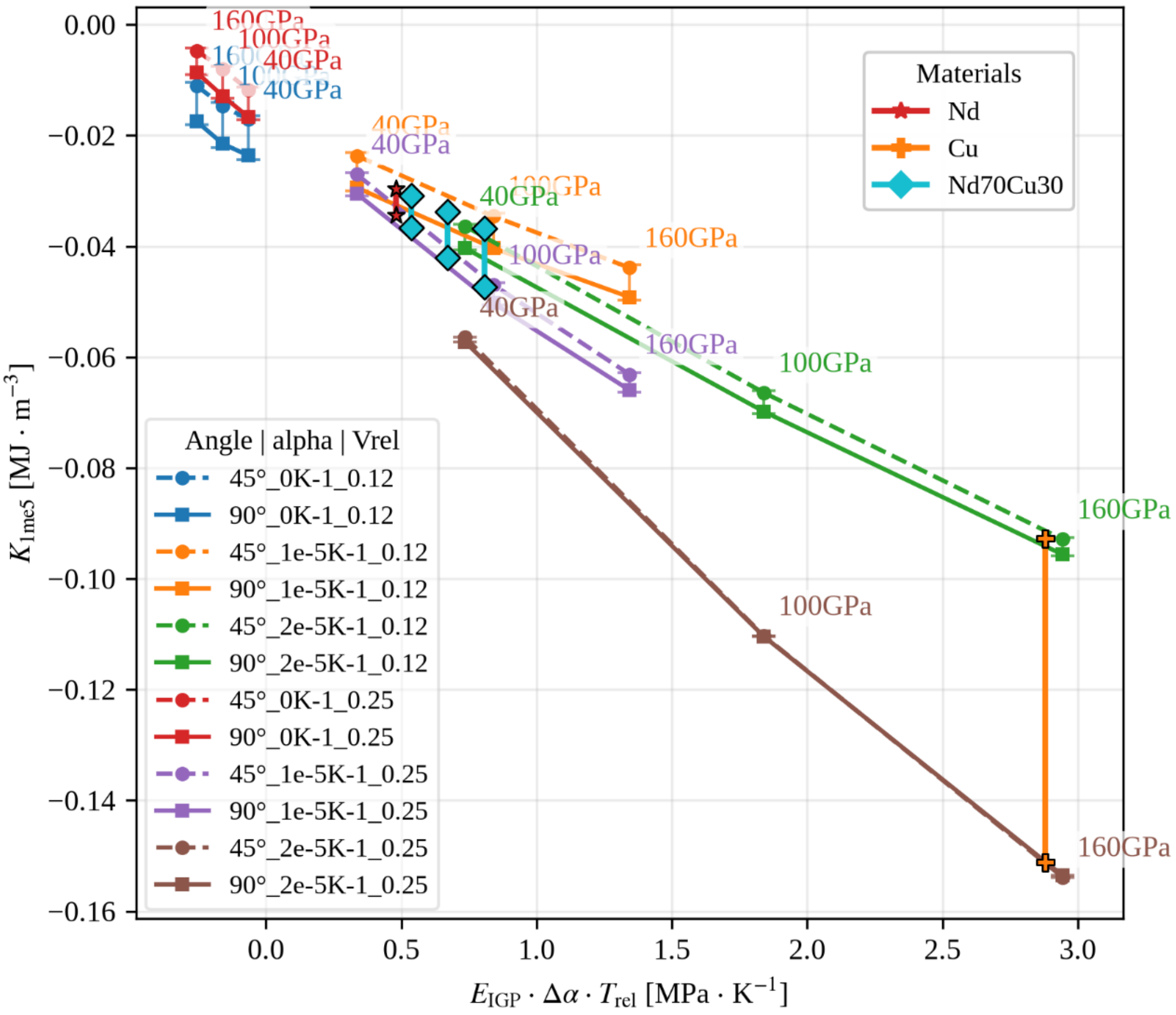

**Figure 6.** Volume-weighted mean $K_{1me5}$ within the lowest 5 vol.% of the main phase as a function of parameter $\chi^* = E_{IGP} \cdot \Delta\alpha \cdot T_{rel}$.

Within the investigated parameter range, the mechanical contribution reduces the effective MA of $Nd_2Fe_{14}B$ relative to the stress-free state of the polycrystalline system. Extrapolation of the relationship toward negative differences in the coefficients of linear thermal expansion indicates the potential use of intergranular materials with negative thermal expansion [38] to exploit this mechanical contribution beneficially.

Micromagnetic simulations were performed using the MaMMoS software suite.[31] A fixed intergranular-phase thickness of 4 nm was considered, and the magnetic parameters were adopted from Rebernik et al.[20] Within the investigated range, the coercivity exhibits a quasi-linear dependence on $E_{IGP} \cdot \Delta\alpha \cdot T_{rel}$ (**Figure 7**). The calculated coercivity $\mu_0 H_c$ ranges from approximately 3.20 T for the least favorable combination of thermomechanical properties to approximately 3.25 T for Nd- and Nd–Cu-based intergranular phases. In the absence of the mechanically induced contribution to MA, the calculated coercivity was 3.26 T. For a hypothetical intergranular phase with $E_{IGP} = 200$ GPa and $\alpha_{IGP} = -2 \times 10^{-5}$ $K^{-1}$, the coercivity reaches approximately 3.33 T. The regression lines for central-grain misorientation angles of 45° and 90° are nearly parallel; however, the coercivity for the 45° misorientation is systematically lower by approximately 0.01 T. Thus, the mechanically induced change in local MA may modify the conditions for reverse-magnetization nucleation and, consequently, the coercivity.

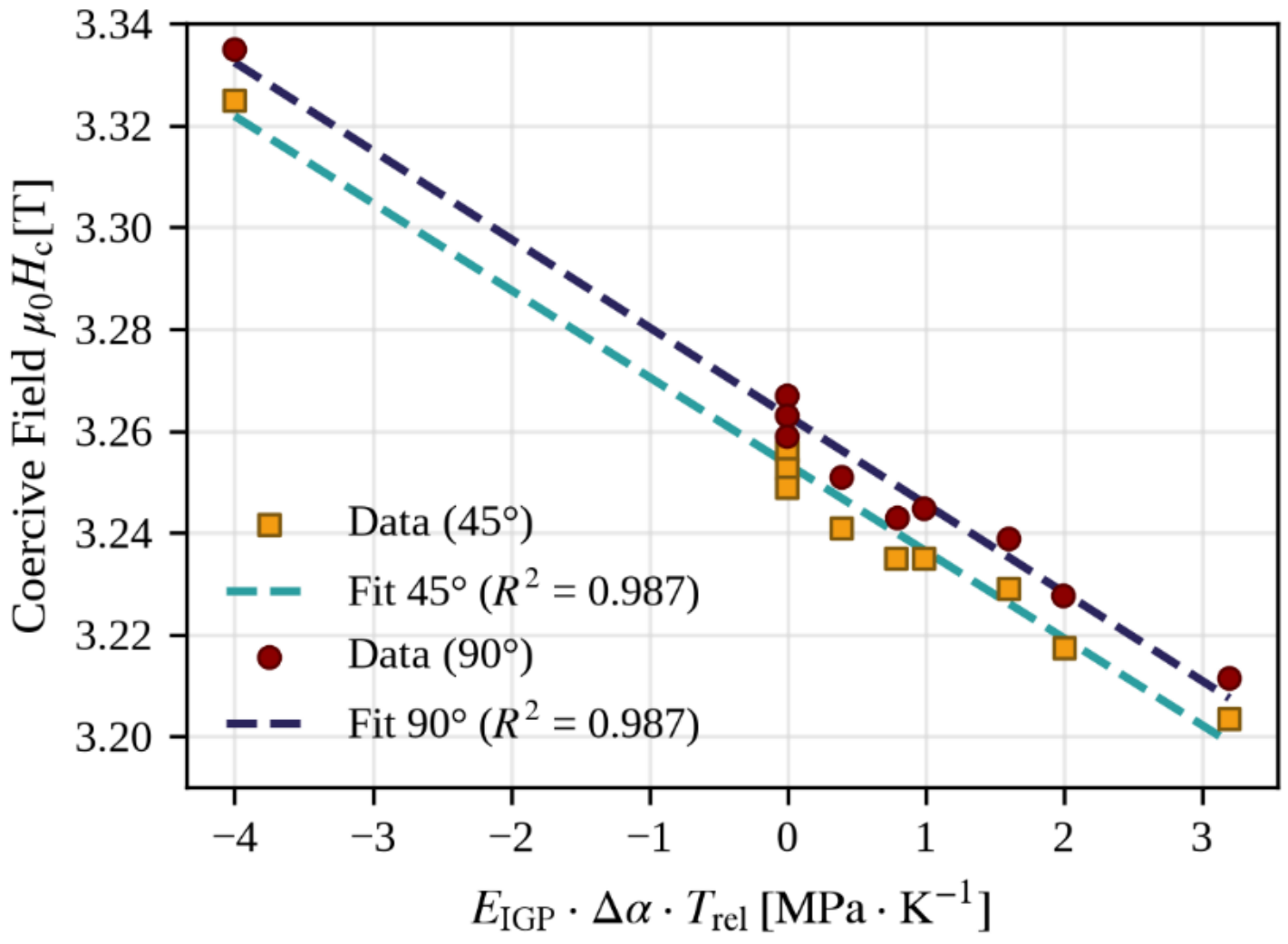

**Figure 7.** Coercivity as a function of $E_{\mathrm{IGP}}\Delta\alpha$ for a 4 nm IGP and central-grain misorientations of 45° and 90°.

The calculations also show that the maximum absolute principal elastic strains in the system with a 4 nm Nd intergranular phase are approximately 0.1%, which is of the same order of magnitude as the experimentally reported values..[8] For $Nd_{70}Cu_{30}$, these values are approximately 0.12%, whereas for Cu they are on the order of 0.3%.

A substantial misorientation of an individual grain causes a local increase in stresses and strains in neighboring grains that, for the configurations considered, does not exceed 20–50% relative to the fully textured system. Grain misorientation alone therefore does not produce a several-fold increase in local strain. This result indicates that the more pronounced effect of misorientation predicted by Yi et al. is probably associated with additional factors not included in the present model.[13]

Inclusions with a high generalized thermal stiffness have a substantially stronger effect on local strain; neodymium oxide phases are a representative example. To assess this effect, an additional simulation was performed in which the central grain was assigned the limiting thermomechanical properties considered for neodymium oxide, $E$ = 285 GPa and $\alpha = 16.2 \times 10^{-6}\ \mathrm{K}^{-1}$, with an IGP thickness of 2 nm. In this configuration, the von Mises stress metric $\sigma_{\mathrm{max5}}$ reached 832 MPa, and the maximum absolute principal elastic strain in the neighboring grains reached 0.62%, which is of the same order of magnitude as the experimentally reported values.[8] The local reduction in MA was approximately 0.44 $MJ·m^{-3}$, corresponding to 13% of the adopted reference value $K_1 = 3.3$ $MJ·m^{-3}$ for the stress-free crystal.[17] The substantial uncertainty in the chemical and phase composition of oxide inclusions in Nd–Fe–B magnets,[20] and consequently in their thermomechanical properties, means that this result should primarily be regarded as an upper-bound estimate of the influence of such inclusions.

Strains of a substantially higher order, reaching 3% and observed experimentally in individual $Nd_2Fe_{14}B$ grains by Guan et al., were not obtained for the model systems and parameter range considered here.[9]

The present study does not address residual stresses and local strains in nanoscale triple junctions; analysis of these regions constitutes a separate direction for future work. Nevertheless, phase transformations accompanied by volume changes in secondary or intergranular phases during solidification within closed triple junctions and cavities may generate additional local stress and strain concentrations and thereby contribute to degradation of the intrinsic magnetic properties of $Nd_2Fe_{14}B$. [7]

## 6. Conclusions

Thermally induced residual stresses and strains were investigated using a microstructure-resolved finite-element model comprising 27 $Nd_2Fe_{14}B$ grains and an intergranular phase, with symmetry boundary conditions applied. In the main factorial series, the volume-weighted mean von Mises stress within the most highly stressed 5 vol.% of the main phase reached approximately 600 MPa for the selected least favorable combination of thermomechanical parameters, with $E_{IGP} = 160$ GPa, $\alpha_{IGP} = 2 \times 10^{-5}$ $K^{-1}$, $V_{rel} = 0.25$. The effect of central-grain misorientation was comparatively weak: for otherwise identical conditions, the calculated von Mises stresses for the 45° and 90° orientations deviated by 2–16% from the mean value of each corresponding pair of simulations. For the selected thermomechanical parameter combination, the maximum absolute principal elastic strain was approximately 0.4%, corresponding to an estimated local reduction in MA of up to 5%. For Nd- and $Nd_{70}Cu_{30}$-based intergranular phases, the maximum absolute principal elastic strains ranged from 0.10% to 0.15%, corresponding to an MA reduction of approximately 1%. For the Cu-based IGP, the maximum absolute principal elastic strain reached 0.3%, while the estimated MA reduction was approximately 5%. In the additional scenario involving a large inclusion assigned the properties of neodymium oxide, the von Mises stress reached ≈ 830 MPa, the maximum absolute principal elastic strain was approximately 0.6%, and the estimated local MA reduction reached 13%. The established relationships between the mechanical response and the generalized thermal stiffness of the intergranular phase enable preliminary estimates of residual stresses for positive values of this parameter without requiring a separate finite-element simulation for each parameter combination. The calculated mechanically induced local changes in MA were subsequently incorporated into micromagnetic simulations to evaluate coercivity.

# Appendix A. Thermomechanical Properties of $Nd_2Fe_{14}B$

The temperature-dependent change in crystal dimensions is described by a second-rank tensor whose components along the principal crystallographic axes are represented by the corresponding coefficients of thermal expansion. These coefficients depend on the temperature interval (**Figure A1**). In particular, for a temperature change from 300 to 800 K, the coefficients of thermal expansion of $Nd_2Fe_{14}B$ along its principal crystallographic axes are

$$T_\alpha = \begin{bmatrix} -7.5 \cdot 10^{-7} & 0 & 0 \\ 0 & -7.5 \cdot 10^{-7} & 0 \\ 0 & 0 & 62 \cdot 10^{-7} \end{bmatrix}, \text{ K}^{-1}. \tag{A1}$$

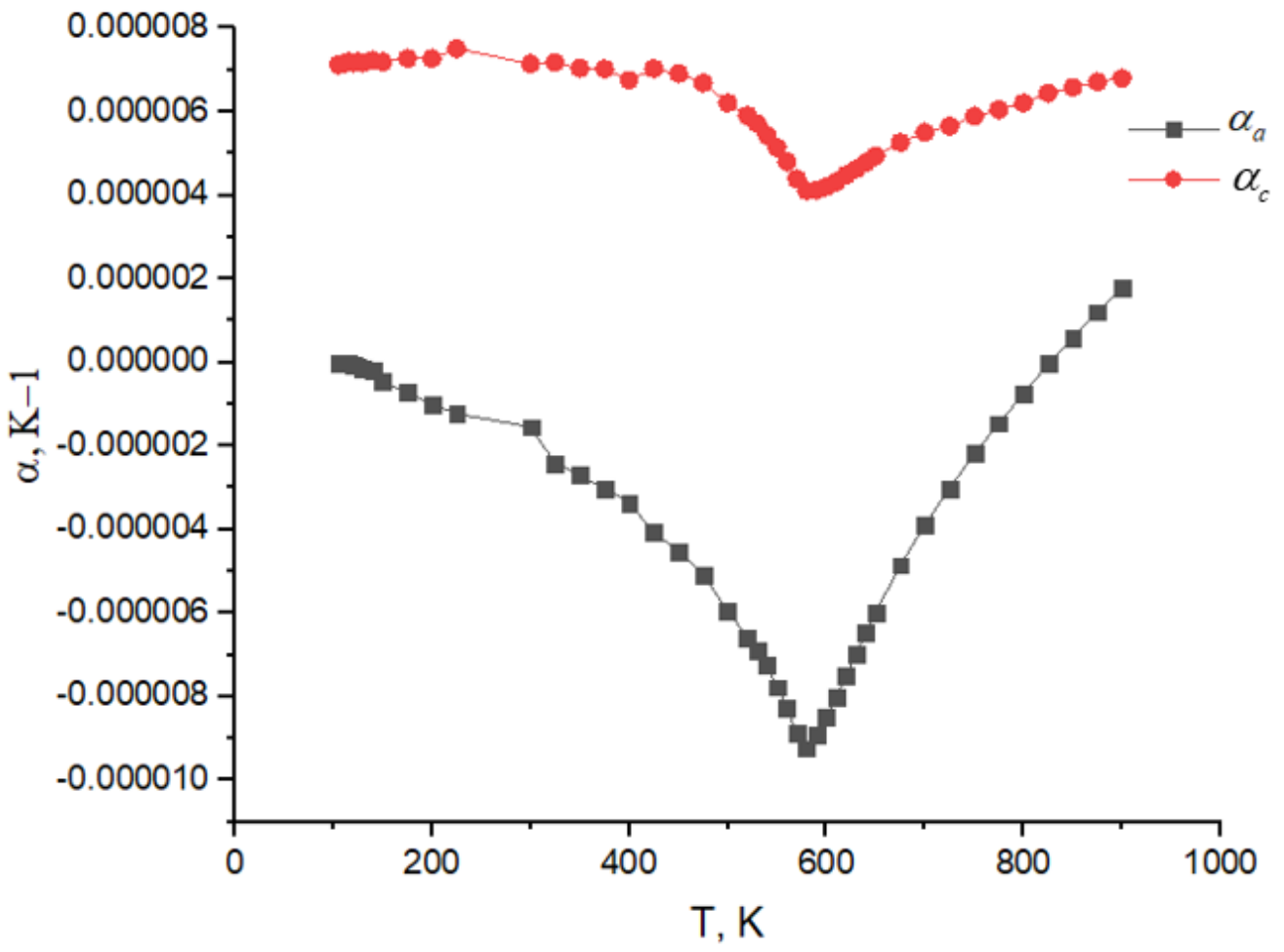

**Figure A1.** Temperature dependence of coefficients of linear thermal expansion, with an initial reference temperature $T_0$ = 300 K. The graph was prepared by the authors based on numerical data [6]

Because the crystallographic orientation of each crystal in the system may be arbitrary, its thermomechanical properties depend on orientation. In the global coordinate system, the orientations of the local principal crystallographic axes are defined using the rotation matrix

$$R = \begin{pmatrix} l_{ax} & l_{ay} & l_{az} \\ l_{bx} & l_{by} & l_{bz} \\ l_{cx} & l_{cy} & l_{cz} \end{pmatrix}, \tag{A2}$$

where $l_{ij}$ are the directional cosines between the axes in the global coordinate system XYZ and the coordinate system of the principal crystallographic axes a, b, c (Figure 1b), which are associated with the directions of crystallographic axes [100], [010], [001].

The direction cosines depend on the adopted rotation convention.[39]

The coefficient of thermal expansion in an arbitrary direction d is

$$\alpha_d(\alpha, \beta, \gamma) = \alpha_a + {l_{cd}}^2 \left( \alpha_c - \alpha_a \right). \tag{A3}$$

The stiffness matrix [18] and the compliance matrix of an $Nd_2Fe_{14}B$ crystal have the following forms:

$$C = \begin{bmatrix} 234 & 92 & 88 & 0 & 0 & 0 \\ 92 & 234 & 88 & 0 & 0 & 0 \\ 88 & 88 & 228 & 0 & 0 & 0 \\ 0 & 0 & 0 & 64 & 0 & 0 \\ 0 & 0 & 0 & 0 & 64 & 0 \\ 0 & 0 & 0 & 0 & 0 & 54 \end{bmatrix}, \text{ GPa} \tag{A4}$$

$$s = \begin{bmatrix} 5,80 & -1.77 & -1.56 & 0 & 0 & 0 \\ -1,77 & 5.80 & -1.56 & 0 & 0 & 0 \\ -1,56 & -1.56 & 5.59 & 0 & 0 & 0 \\ 0 & 0 & 0 & 15.6 & 0 & 0 \\ 0 & 0 & 0 & 0 & 15.6 & 0 \\ 0 & 0 & 0 & 0 & 0 & 18.8 \end{bmatrix} \times 10^{-12}, \frac{1}{Pa} \tag{A5}$$

where $s_{ij}$ are the coefficients of the material compliance matrix in the simple axes of the crystal, for a tetragonal structure [40]

$$s_{11} = \frac{C_{33}}{2C_{33}\left(C_{11} + C_{12}\right) - 4{C_{13}}^2} + \frac{1}{2\left(C_{11} - C_{12}\right)}; \tag{A6}$$

$$s_{12} = \frac{C_{33}}{2C_{33}\left(C_{11} + C_{12}\right) - 4{C_{13}}^2} - \frac{1}{2\left(C_{11} - C_{12}\right)}; \tag{A7}$$

$$s_{13} = -\frac{C_{13}}{C_{33}\left(C_{11} + C_{12}\right) - 2{C_{13}}^2}; \tag{A8}$$

$$s_{33} = \frac{C_{11} + C_{12}}{C_{33}\left(C_{11} + C_{12}\right) - 2{C_{13}}^2}; \tag{A9}$$

$$s_{44} = \frac{1}{C_{44}}; \tag{A10}$$

$$s_{66} = \frac{1}{C_{66}}. \tag{A11}$$

The Young’s modulus in a given direction *d* is a function of the direction cosines and, for a tetragonal crystal, can be expressed as [41]

$$E_d(\alpha,\beta,\gamma)=\frac{1}{s_{11}\left({l_{ax}}^4+{l_{bx}}^4\right)+s_{33}{l_{cx}}^4+\left(2s_{12}+s_{66}\right){l_{ax}}^2{l_{bx}}^2+\left(2s_{13}+s_{44}\right){l_{cx}}^2\left(1-{l_{cx}}^2\right)}. \tag{A12}$$

The Poisson ratios in the principal crystallographic coordinate system are [41]

$$\nu_{ab}=\nu_{ba}=\frac{C_{12}C_{33}-C_{13}C_{23}}{C_{11}C_{33}-C_{13}C_{13}}; \tag{A13}$$

$$\nu_{ca}=\nu_{cb}=\frac{C_{13}C_{22}-C_{12}C_{23}}{C_{11}C_{22}-C_{12}C_{12}}; \tag{A14}$$

$$\nu_{bc}=\nu_{ac}=\frac{C_{11}C_{23}-C_{12}C_{13}}{C_{11}C_{33}-C_{13}C_{13}}. \tag{A15}$$

The calculated values of the Young’s moduli and Poisson ratios along the principal crystallographic axes are: $E_a=E_b=E_{\max}$ = 183.2 GPa; $E_c$ = 180.5 GPa; $E_{\min}$ = 152 GPa; $\nu_{ab}=\nu_{ba}$ = 0.290; $\nu_{ca}=\nu_{cb}$ = 0.270; $\nu_{bc}=\nu_{ac}$ = 0.274.

# Appendix B. Derivation of Theoretical Relationships

When the temperature of the system changes, residual strains and stresses develop in each body. According to the principle of superposition, the strain of body1 along the X axis can be written as

$$\varepsilon_{1x} = \varepsilon_{1x}^{T} + \varepsilon_{1x}^{\sigma_x} - \nu_{1xz}\varepsilon_{1z}^{\sigma_z}, \tag{B1}$$

where

$\varepsilon_{1x}^{T} = \alpha_{1x} \cdot \Delta T$ is the free thermal strain of body1 in the X direction, $\alpha_{1x}$ is the coefficient of the thermal expansion in the X direction;

$\Delta T$ - temperature change of the body;

$\varepsilon_{1x}^{\sigma_x}$ - is the deformation of the body1 in the X direction due to the stress $\sigma_{1x}$;

according to Hooke's law $\varepsilon_{1x}^{\sigma_x} = \sigma_{1x} / E_{1x}$,

where $E_{1x}$ is Young's modulus of the body in the X direction;

$\varepsilon_{1x}^{\sigma_z}$ - strain of the body1 in the X direction from the effect of stress $\sigma_{1z}$,

according to Hooke's law $\varepsilon_{1x}^{\sigma_z} = -\nu_{1xz}\varepsilon_{1z}^{\sigma_z} = -\nu_{1xz}\sigma_{1z} / E_{1z}$,

where $E_{1z}$ is Young’s modulus of body1 along the Z direction, and $\nu_{1xz}$ is the Poisson’s ratio relating the transverse strain along X to loading along Z.

The strains of body1 and 2 along the X and Z directions are written analogously, taking the constitutive equations into account:

$$\varepsilon_{1x} = \varepsilon_{1x}^{T} + \varepsilon_{1x}^{\sigma_x} - \nu_{1xz}\varepsilon_{1z}^{\sigma_z} = \alpha_{1x} \cdot \Delta T + \sigma_{1x} / E_{1x} - \nu_{1xz}\sigma_{1z} / E_{1z}; \tag{B2}$$

$$\varepsilon_{2x} = \varepsilon_{2x}^{T} + \varepsilon_{2x}^{\sigma_x} - \nu_{2xz}\varepsilon_{2z}^{\sigma_z} = \alpha_{2x} \cdot \Delta T + \sigma_{2x} / E_{2x} - \nu_{2xz}\sigma_{2z} / E_{2z}; \tag{B3}$$

$$\varepsilon_{1z} = \varepsilon_{1z}^{T} + \varepsilon_{1z}^{\sigma_z} - \nu_{1zx}\varepsilon_{1x}^{\sigma_x} = \alpha_{1z} \cdot \Delta T + \sigma_{1z} / E_{1z} - \nu_{1zx}\sigma_{1x} / E_{1x}; \tag{B4}$$

$$\varepsilon_{2z} = \varepsilon_{2z}^{T} + \varepsilon_{2z}^{\sigma_z} - \nu_{2zx}\varepsilon_{2x}^{\sigma_x} = \alpha_{2z} \cdot \Delta T + \sigma_{2z} / E_{2z} - \nu_{2zx}\sigma_{2x} / E_{2x}. \tag{B5}$$

According to the model shown in Figure 1b, the strain-compatibility equations can be written as follows:

$$\varepsilon_{1x} = \varepsilon_{2x}; \tag{B6}$$

$$\varepsilon_{1z} = \varepsilon_{2z}. \tag{B7}$$

In addition, the force-equilibrium equations in each direction can be written as follows:

$$\sigma_{1x} A_{1x} + \sigma_{2x} A_{2x} = 0; \tag{B8}$$

$$\sigma_{1z} A_{1z} + \sigma_{2z} A_{2z} = 0, \tag{B9}$$

where $A_{1x}, A_{2x}, A_{1z}, A_{2z}$ are the cross-section areas of bodies1 and 2 in the corresponding directions.

Simultaneous solution of Equations (B2)–(B9) gives the following expressions for the stresses

$$\sigma_{1x} = \frac{\alpha_{1x} - \alpha_{2x} + \nu_{1xz}\left(\alpha_{1z} - \alpha_{2z}\right)}{\nu_{1xz}\nu_{2zx} - 1} \frac{E_{1x}E_{2x}}{K_{Ax}E_{2x} + E_{1x}} K_{Ax} \cdot \Delta T; \tag{B10}$$

$$\sigma_{1z} = \frac{\alpha_{1z} - \alpha_{2z} + \nu_{1zx}\left(\alpha_{1x} - \alpha_{2x}\right)}{\nu_{2xz}\nu_{1zx} - 1} \frac{E_{1z}E_{2z}}{K_{Az}E_{2z} + E_{1z}} K_{Az} \cdot \Delta T; \tag{B11}$$

$$\sigma_{2x} = \sigma_{1x} / K_{Ax}, \ \sigma_{2z} = \sigma_{1z} / K_{Az},$$

where $K_{Ax} = A_{2x} / A_{1x}$, $K_{Az} = A_{2z} / A_{1z}$ are the ratio of the cross section areas of the bodiesin the corresponding directions.

The corresponding strain solution is

$$\varepsilon_{x} = \varepsilon_{1x} = \varepsilon_{2x} = \frac{\alpha_{1x} - \alpha_{2x} + \nu_{1xz}\left(\alpha_{1z} - \alpha_{2z}\right)}{\nu_{1xz}\nu_{2zx} - 1} \frac{E_{2x}}{K_{Ax}E_{2x} + E_{1x}} K_{Ax} \cdot \Delta T + \alpha_{1x}\Delta T; \tag{B12}$$

$$\varepsilon_{z} = \varepsilon_{1z} = \varepsilon_{2z} = \frac{\alpha_{1z} - \alpha_{2z} + \nu_{1zx}\left(\alpha_{1x} - \alpha_{2x}\right)}{\nu_{2xz}\nu_{1zx} - 1} \frac{E_{2z}}{K_{Az}E_{2z} + E_{1z}} K_{Az} \cdot \Delta T + \alpha_{1z}\Delta T. \tag{B13}$$

## Acknowledgements

This work was funded by the European Union under Horizon Europe, Grant Agreement No. 101129888 (GREENE). Views and opinions expressed are those of the authors and do not necessarily reflect those of the European Union, the European Commission, or the European Health and Digital Executive Agency (HaDEA). Neither the European Union nor the granting authority can be held responsible for them.

## Conflict of Interest

The authors declare no financial or commercial conflicts of interest.

## Data Availability Statement

The data generated and analyzed during this study are available from the corresponding author upon reasonable request.

## Author Contributions

Oleksandr Hrushko: Conceptualization, Supervision, Investigation, Formal analysis, Writing – original draft, review and editing.

Inna Kyrytsya: Methodology, Validation, Writing – original draft.

Serhii Sukhorukov: Formal analysis, Writing – review and editing.

Wilfried Hortschitz: Visualization, Data curation, Writing – review and editing.

Thomas Schrefl: Project administration, Software, Resources, Funding acquisition.

# References

1. A. Tabatabaeian, A. R. Ghasemi, M. M. Shokrieh, B. Marzbanrad, M. Baraheni, and M. Fotouhi, “Residual Stress in Engineering Materials: A Review,” *Advanced Engineering Materials* 24, no. 3 (2022): 2100786. https://doi.org/10.1002/adem.202100786

2. T. T. Sasaki, T. Ohkubo, and K. Hono, “Structure and Chemical Compositions of the Grain Boundary Phase in Nd–Fe–B Sintered Magnets,” *Acta Materialia* 115 (2016): 269–277. https://doi.org/10.1016/j.actamat.2016.05.035

3. T. T. Sasaki, T. Ohkubo, and K. Hono, “Microstructure of Nd–Fe–B Sintered Magnets: Structure of Grain Boundaries and Interfaces,” *Journal of the Japan Institute of Metals and Materials* 81, no. 1 (2017): 2–10. https://doi.org/10.2320/jinstmet.JA201606

4. W. F. Li, T. Ohkubo, T. Akiya, H. Kato, and K. Hono, “The Role of Cu Addition in the Coercivity Enhancement of Sintered Nd–Fe–B Permanent Magnets,” *Journal of Materials Research* 24, no. 2 (2009): 413–420. https://doi.org/10.1557/JMR.2009.0041

5. T.-H. Kim, S.-R. Lee, D.-H. Kim, S. Nam-Kung, and T.-S. Jang, “Microstructural Evolution of Triple Junction and Grain Boundary Phases of a Nd–Fe–B Sintered Magnet by Post-Sintering Annealing,” *Journal of Applied Physics* 109, no. 7 (2011): 07A703. https://doi.org/10.1063/1.3561805

6. S. Kobayashi, A. Martín-Cid, K. Toyoki, et al., “Effects of Texture on Lattice Constants of $Nd_2Fe_{14}B$ and Their Relationship with Internal Stress in Nd–Fe–B Permanent Magnets,” *Physical Review Materials* 4, no. 9 (2020): 094405. https://doi.org/10.1103/PhysRevMaterials.4.094405

7. T. Mura, “Micromechanics of Defects in Solids, 2nd ed.,” *Springer, Dordrecht, The Netherlands* (1987). https://doi.org/10.1007/978-94-009-3489-4

8. Y. Murakami, T. T. Sasaki, T. Ohkubo, and K. Hono, “Strain Measurements from $Nd_2Fe_{14}B$ Grains in Sintered Magnets Using Artificial Moiré Fringes,” *Acta Materialia* 101 (2015): 101–106. https://doi.org/10.1016/j.actamat.2015.08.058

9. S. Guan, Z. Wang, X. Bao, et al., “Local Lattice Distortion and Magnetization Reversal in Nd–Fe–B Permanent Magnets,” *Acta Materialia* (2026): 122688. https://doi.org/10.1016/j.actamat.2026.122688

10. F. Otto, L. Niermann, T. Niermann, and M. Lehmann, “ Analyzing Surface Relaxation in TEM-Lamella: A Method for Revealing Alloy Concentrations at Strained Semiconductor Interfaces,” *Microscopy and Microanalysis* 30, no. Supplement 1 (2024): ozae044.142. https://doi.org/10.1093/mam/ozae044.142

11. X. Zhong, C. A. Wade, P. J. Withers, et al., “Comparing $Xe^+$ pFIB and $Ga^+$ FIB for TEM Sample Preparation of Al Alloys: Minimising FIB-Induced Artefacts,” *Journal of Microscopy* 282, no. 2 (2021): 101–112. https://doi.org/10.1111/jmi.12983

12. C. H. de Groot and K. de Kort, “Magnetoelastic Anisotropy in NdFeB Permanent Magnets,” *Journal of Applied Physics* 85, no. 12 (1999): 8312–8316. https://doi.org/10.1063/1.370675

13. M. Yi, H. Zhang, O. Gutfleisch, and B.-X. Xu, “Multiscale Examination of Strain Effects in Nd–Fe–B Permanent Magnets,” *Physical Review Applied* 8, no. 1 (2017): 014011. https://doi.org/10.1103/PhysRevApplied.8.014011

14. L. Exl, D. Suess, and T. Schrefl, “Micromagnetism,” *Handbook of Magnetism and Magnetic Materials, Vol. 1, edited by J. M. D. Coey and S. S. P. Parkin, Springer, Cham, Switzerland* (2021): 347–390. https://doi.org/10.1007/978-3-030-63101-7_7-1

15. J. Fischbacher, A. Kovacs, H. Oezelt, et al., “On the Limits of Coercivity in Permanent Magnets,” *Applied Physics Letters* 111, no. 7 (2017): 072404. https://doi.org/10.1063/1.4999315

16. A. Kovacs, J. Fischbacher, H. Oezelt, et al., “Physics-Informed Machine Learning Combining Experiment and Simulation for the Design of Neodymium–Iron–Boron Permanent Magnets with Reduced Critical-Elements Content,” *Frontiers in Materials* 9 (2023): 1094055. https://doi.org/10.3389/fmats.2022.1094055

17. M. Komelj, S. Saeed, A. Vishwakarma, K. Žužek, and S. Šturm, “Influence of Strain and Correlation Effects on the Magnetocrystalline Anisotropy of $Nd_2Fe_{14}B$,” *Journal of Magnetism and Magnetic Materials* 656 (2026): 174460. https://doi.org/10.1016/j.jmmm.2026.174460

18. A. Kubo, J. Wang, and Y. Umeno, “Development of Interatomic Potential for Nd–Fe–B Permanent Magnet and Evaluation of Magnetic Anisotropy Near the Interface and Grain Boundary,” *Modelling and Simulation in Materials Science and Engineering* 22, no. 6 (2014): 065014. https://doi.org/10.1088/0965-0393/22/6/065014

19. Ch. Laks, J. Pelleg, and L. Zevin, “ Notes on the Nd-Cu system,” *Journal of the Less-Common Metals* 102 (1984): 23–29. https://doi.org/10.1016/0022-5088(84)90385-0

20. M. Rebernik Gracej, T. Tomše, B. Podmiljšak, et al., “ Single-grain grain-boundary engineering with Nd-Cu for sustainable recycling and reprocessing of Nd-Fe-B magnets” *Journal of Alloys and Compounds* 1050 (2026): 185605. https://doi.org/10.1016/j.jallcom.2025.185605

21. T. Koyama, Y. Tsukada, and T. Abe, “Computational Thermodynamics and Microstructure Simulations to Understand the Role of Grain Boundary Phase in Nd–Fe–B Hard Magnets,” *Science and Technology of Advanced Materials* 22, no. 1 (2021): 1–13. https://doi.org/10.1080/14686996.2020.1859339

22. Y. Luo, “Improved Voigt and Reuss Formulas with the Poisson Effect,” *Materials* 15, no. 16 (2022): 5656. https://doi.org/10.3390/ma15165656

23. A. F. Bower, “Applied Mechanics of Solids,” *CRC Press, Boca Raton, FL, USA* (2010). https://doi.org/10.1201/9781439802489

24. S. Erokhin and D. Berkov, “Optimization of Nanocomposite Materials for Permanent Magnets: Micromagnetic Simulations of the Effects of Intergrain Exchange and the Shapes of Hard Grains,” *Physical Review Applied* 7, no. 1 (2017): 014011. https://doi.org/10.1103/PhysRevApplied.7.014011

25. J.-H. Kim and C.-S. Kim, “Micromagnetic study on $Nd_2Fe_{14}B/\alpha$-Fe nanocomposite with inter-granular phase,” *AIP Advances* 13, no. 8 (2023): 085201. https://doi.org/10.1063/5.0151976

26. Ansys, “LS-DYNA,” *Official Software Website*. https://lsdyna.ansys.com (accessed 25 September 2026)

27. R. Quey, P. R. Dawson, and F. Barbe, “Large-Scale 3D Random Polycrystals for the Finite Element Method: Generation, Meshing and Remeshing,” *Computer Methods in Applied Mechanics and Engineering* 200, no. 17–20 (2011): 1729–1745. https://doi.org/10.1016/j.cma.2011.01.002

28. Neper, “Morphology Options, Version 5.0.0,” *Neper Documentation*. https://neper.info/doc/neper_t.html (accessed 25 September 2026)

29. SALOME Platform, “Version 9.14.0,” *Official Project Website*. https://www.salome-platform.org (accessed 25 September 2026)

30. J. Ahrens, B. Geveci, and C. Law, “ParaView: An End-User Tool for Large Data Visualization,” *Visualization Handbook, edited by C. D. Hansen and C. R. Johnson, Elsevier, Burlington, MA, USA* (2005): 717–731. https://dx.doi.org/10.1016/B978-012387582-2/50038-1

31. MaMMoS, “Magnetic Multiscale Modelling Suite,” *Official Project Website*. https://mammos-project.github.io (accessed 25 September 2026)

32. M. Shafiq, S. Arif, I. Ahmad, et al., “Elastic and Mechanical Properties of Lanthanide Monoxides,” *Journal of Alloys and Compounds* 618 (2015): 292–298. https://doi.org/10.1016/j.jallcom.2014.08.171

33. M. Ranga Rao, N. Gopi Krishna, and S. Chandra Lingam, “ Thermal expansion of lanthanum and neodymium oxides from 300–1000 K from measurements of attenuation of gamma rays,” *Physica Scripta* 96, no. 5 (2021): 055703. https://doi.org/10.1088/1402-4896/abe6bc

34. G. A. Zickler, P. Toson, A. Asali, and J. Fidler, “ Nanoanalytical TEM studies and micromagnetic modelling of Nd-Fe-B magnets,” *arXiv preprint* (2015): arXiv:1510.01958v2. https://arxiv.org/abs/1510.01958

35. T. Maki, R. Uchikoshi, R. Ishii, M. Natsumeda, T. Nishiuchi, and M. Takezawa, “Influence of Misorientation Angle Between Adjacent Grains on Magnetization Reversal in Nd–Fe–B-Based Sintered Magnet,” *Journal of the Magnetics Society of Japan* 42, no. 2 (2018): 24–29. https://doi.org/10.3379/msjmag.1803R004

36. C. Kuhrt, L. Schultz, K. Schnitzke, S. Hock, and R. Behrensmeier, “High-Temperature Compressive Plastic Deformation of $Nd_2Fe_{14}B$ Single Crystals,” *Applied Physics Letters* 59, no. 12 (1991): 1418–1420. https://doi.org/10.1063/1.105325

37. D. Samadian, I. B. Muhit, and N. Dawood, “Application of Data-Driven Surrogate Models in Structural Engineering: A Literature Review,” *Archives of Computational Methods in Engineering* 32 (2025): 735–784. https://doi.org/10.1007/s11831-024-10152-0

38. K. Takenaka, “ Progress of Research in Negative Thermal Expansion Materials: Paradigm Shift in the Control of Thermal Expansion,” *Frontiers in Chemistry* 6 (2018): 267. https://doi.org/10.3389/fchem.2018.00267

39. H.-J. Bunge, “Texture Analysis in Materials Science: Mathematical Methods,” *Butterworths, London, UK* (1982)

40. W. Boas and J. K. Mackenzie, “Anisotropy in Metals,” *Progress in Metal Physics* 2 (1950): 90–120. https://doi.org/10.1016/0502-8205(50)90006-2

41. W. F. Hosford, “The Mechanics of Crystals and Textured Polycrystals,” *Oxford University Press, New York, NY, USA* (1993)

42. W. M. Haynes, ed., “CRC Handbook of Chemistry and Physics, 97th ed.,” *CRC Press, Boca Raton, FL, USA* (2016)

43. J. Yu, S. Jiang, D. Sun, P. Lin, and Y. Zhang, “Correlation of mechanical properties and electronic structures for NdFeB permanent magnet under hydrostatic pressure based on first-principle calculation,” *Journal of Materials Research and Technology* 18 (2022): 3410–3420. https://doi.org/10.1016/j.jmrt.2022.03.189

44. S. Stecura and W. J. Campbell, “Thermal Expansion and Phase Inversion of Rare-Earth Oxides,” Report of Investigations 5847, U.S. Department of the Interior, Bureau of Mines, Washington, DC, USA (1961).

45. R. A. Schapery, “Thermal Expansion Coefficients of Composite Materials Based on Energy Principles,” *Journal of Composite Materials* 2 (1968), 380–404. https://doi.org/10.1177/002199836800200308